\documentclass[10pt,journal,compsoc]{IEEEtran}
\ifCLASSOPTIONcompsoc
  \usepackage[nocompress]{cite}
\else
  \usepackage{cite}
\fi
\usepackage{amsmath,amssymb,amsfonts}
\usepackage{algorithm}
\usepackage{algorithmic}
\usepackage{graphicx}
\usepackage{textcomp}
\usepackage{xcolor}
\usepackage{url}
\usepackage{stfloats}
\def\BibTeX{{\rm B\kern-.05em{\sc i\kern-.025em b}\kern-.08em
    T\kern-.1667em\lower.7ex\hbox{E}\kern-.125emX}}

\usepackage{booktabs}
\usepackage{hyperref}
\usepackage{xspace}
\usepackage{capt-of}
\usepackage{siunitx}
\usepackage{xcolor}
\usepackage{colortbl}
\usepackage{adjustbox}
\usepackage{listings}
\usepackage{tikz}
\definecolor{PseudoCodeKeyword}{RGB}{0, 112, 192}
\definecolor{PseudoCodeComment}{RGB}{190, 0, 0}
\definecolor{PseudoCodeRule}{RGB}{65, 65, 65}
\lstdefinelanguage{PaperPseudo}{
  morekeywords={void,int,bool,float,double,char,if,else,then,while,for,do,return,break,continue,TRUE,FALSE,true,false,NULL,null},
  sensitive=true,
  morecomment=[l]{\#},
  morecomment=[l]{//},
  alsoletter={_}
}
\lstdefinestyle{paperpseudocode}{
  language=PaperPseudo,
  basicstyle=\ttfamily\scriptsize,
  keywordstyle=\color{PseudoCodeKeyword}\bfseries,
  commentstyle=\color{PseudoCodeComment},
  identifierstyle=\itshape,
  columns=fullflexible,
  keepspaces=true,
  showstringspaces=false,
  upquote=true,
  frame=tb,
  framerule=0.55pt,
  rulecolor=\color{PseudoCodeRule},
  xleftmargin=0.2em,
  framexleftmargin=0.2em,
  aboveskip=0.3em,
  belowskip=0.3em,
  breaklines=false
}
\lstnewenvironment{paperpseudocode}[1][]{
  \lstset{style=paperpseudocode,#1}
}{}

\lstdefinestyle{papercode}{
  basicstyle=\fontencoding{T1}\fontfamily{zi4}\fontsize{8.5}{10.5}\selectfont\color{black},
  keywordstyle=\color{PseudoCodeKeyword}\bfseries,
  commentstyle=\color[RGB]{0,140,0},
  stringstyle=\color{black},
  numbers=none,
  xleftmargin=0pt,
  columns=fullflexible,
  keepspaces=true,
  showstringspaces=false,
  upquote=true,
  frame=none,
  aboveskip=0.4em,
  belowskip=0.6em
}
\lstnewenvironment{papercode}[1][]{
  \lstset{style=papercode,#1}
}{}

\usepackage{amsthm}

\definecolor{SecondBlue}{RGB}{32, 94, 166}
\definecolor{ImproveGreen}{RGB}{34, 125, 76}
\definecolor{DegBest}{RGB}{0, 100, 0}
\definecolor{DegMid}{RGB}{180, 120, 0}
\definecolor{DegWorst}{RGB}{150, 0, 0}
\usepackage{wasysym}
\newcommand{\halfcircle}{\textcolor{DegMid}{\LEFTcircle}}
\newcommand{\flowstep}[1]{%
  \tikz[baseline=-0.5ex]{
    \node[
      circle,
      fill=black,
      inner sep=0pt,
      minimum size=1em
    ] (flowstep) {};
    \node[
      text=white,
      font=\fontsize{6}{6}\selectfont\sffamily\bfseries,
      yshift=0.3pt
    ] at (flowstep.center) {#1};
  }%
}

\newcommand{\myparagraph}[1]{\vspace{0.3\baselineskip}\noindent\textbf{#1}}
\newcommand{\myparagraphul}[1]{\vspace{0.3\baselineskip}\noindent\underline{\textit{#1}}}

\usepackage{multirow}
\usepackage{pifont}

\newcommand{\sysname}{\mbox{\textsc{ElasticSched}}\xspace}


\makeatletter
\g@addto@macro\normalsize{%
  \setlength{\abovedisplayskip}{4pt plus 1pt minus 1pt}%
  \setlength{\belowdisplayskip}{4pt plus 1pt minus 1pt}%
  \setlength{\abovedisplayshortskip}{2pt plus 1pt minus 1pt}%
  \setlength{\belowdisplayshortskip}{4pt plus 1pt minus 1pt}%
}
\makeatother

\hypersetup{
  pdftitle={ElasticSched: SLO-Aware Spatio-Temporal Scheduling for Concurrent Edge GPU Inference},
  pdfauthor={Yuhui Li, Jiannong Cao, Ziheng Qin, Zhaorui Zhang, Mingjin Zhang},
  pdfsubject={Preprint},
  colorlinks=true,
  linkcolor=black,
  citecolor=black,
  urlcolor=SecondBlue
}
\begin{document}

\title{\sysname: SLO-Aware Spatio-Temporal Scheduling for Concurrent Edge GPU Inference}

\author{Yuhui~Li, Jiannong Cao, Ziheng Qin, Zhaorui Zhang, Mingjin Zhang
\IEEEcompsocitemizethanks{\IEEEcompsocthanksitem All authors are with the Department of Computing, The Hong Kong Polytechnic University, Kowloon, Hong Kong SAR.
Contact: Yuhui Li (\href{mailto:merrill.li@connect.polyu.hk}{merrill.li@connect.polyu.hk}).}}

\markboth{ElasticSched --- Preprint}{ElasticSched --- Preprint}

\IEEEtitleabstractindextext{%
\begin{abstract}
Edge GPUs increasingly host concurrent deep neural network (DNN) inference applications in separate processes, but GPU contention can cause individual inference requests to miss the latency deadlines specified by their service-level objectives (SLOs). Temporal scheduling controls when an inference's GPU commands advance, whereas spatial allocation controls the GPU capacity assigned to its command stream. As delaying command release consumes deadline slack while allocating more GPU capacity shortens execution time, meeting per-request SLOs under contention requires jointly coordinating temporal and spatial resources. Yet enforcing SLOs transparently across independent inference processes creates a visibility gap: global coordination requires per-inference boundaries and progress, whereas preserving existing application and inference-backend execution paths leaves the scheduler with only stream-ordered CUDA commands. We present \sysname, an SLO-aware scheduler that jointly controls command release and per-stream GPU capacity across processes while leaving those execution paths unchanged. To achieve this, \sysname buffers intercepted CUDA commands in per-stream queues to recover inference boundaries and progress, then combines this progress with capacity--latency profiles to estimate remaining time under candidate allocations and compare it with the remaining SLO budget. Evaluation of various workloads on an NVIDIA Jetson Orin shows that \sysname improves deadline hit rate by up to 31.9 percentage points over the best-performing temporal-only baseline while preserving best-effort throughput, with 1.5--4.3\% inference-latency overhead and CPU consumption of 5.7\% for process-local clients and 0.15\% for the centralized scheduler.
\end{abstract}

}

\maketitle

\IEEEraisesectionheading{\section{Introduction}\label{sec:introduction}}

\IEEEPARstart{E}{dge} artificial intelligence (Edge AI) is increasingly used to run machine learning inference close to data sources, supporting latency-critical applications such as autonomous driving, embodied intelligence, and unmanned autonomous vehicles~\cite{zhu_urgengo_2025,duan_survey_embodied_2022,xsched_041_sabir_2019_sabirhossainanddeo}. In these deployments, continuous sensor streams, increasingly complex deep neural networks (DNNs), and diverse application tasks cause multiple inference workloads to contend for the limited GPU resources of edge platforms~\cite{zhu_urgengo_2025,xsched_002_alcon_2020_timingofautonomous,shen_xsched_2025,xsched_053_jeong_2022_bandcoordinatedmul,han_pantheon_2024,wang_squeezer_2025}. Such contention makes application-level timing requirements difficult to enforce and can compromise system functionality and reliability~\cite{zhu_urgengo_2025,xsched_002_alcon_2020_timingofautonomous}. Thus, a central systems challenge for Edge AI is enforcing per-inference latency SLOs so that individual inference requests meet their real-time deadlines despite contention for limited GPU resources.

To improve the utilization of scarce GPU resources and the deadline hit rate, existing techniques for concurrent DNN workloads expose two complementary control dimensions: temporal and spatial. Temporal mechanisms influence when GPU work advances. GPU time-sharing multiplexes compute kernels from different applications over time through mechanisms such as NVIDIA's Compute Unified Device Architecture (CUDA) streams, process-level sharing, or runtime scheduling~\cite{xsched_092_nvidia_2025_cudacprogramminggu,nvidia_mps_2026,xsched_060_kato_2011_timegraphgpuschedu,xsched_111_suzuki_2017_gloopaneventdriven}, while kernel launch prioritization biases the launch order of pending kernels so that latency-sensitive work can be issued ahead of best-effort work~\cite{xsched_092_nvidia_2025_cudacprogramminggu,xsched_016_capodieci_2018_deadlinebasedsched,xsched_075_ng_2023_paellalowlatencymo,zhu_urgengo_2025}. Spatial mechanisms determine how much GPU capacity a workload can use. GPU space-sharing partitions the device so that multiple workloads can execute concurrently on disjoint or throttled portions of its capacity, using mechanisms such as hardware-level GPU instances, streaming multiprocessor (SM) quotas, or software-controlled kernel slicing~\cite{nvidia_green_contexts_2026,xsched_010_joshua_2023_hardwarecomputepar,xsched_050_jain_2019_fractionalgpussoft,xsched_100_pai_2013_improvinggpgpuconc}.

However, the central difficulty is coordinating temporal and spatial control across independent processes in an SLO-aware manner while remaining transparent to existing application and inference-backend execution paths. Prior work has shown throughput benefits from dynamic spatial control under concurrent DNN inference~\cite{zhang_sgdrc_2025}. For per-inference SLO enforcement, temporal control determines when an inference's GPU work can advance, while spatial control determines the capacity assigned to its stream and thus affects the inference's execution time. Making both controls SLO-aware requires request-level visibility into inference scope and progress. Representative SLO-aware systems obtain this visibility by co-designing request handling, batching, compiler or runtime components, and model execution~\cite{xsched_075_ng_2023_paellalowlatencymo,xsched_036_gujarati_2020_servingdnnslikeclo,xsched_139_zhang_2023_shepherdservingdnn}. Under this transparency constraint, however, an external runtime receives an SLO for each inference but otherwise observes only stream-ordered CUDA commands from each process, not inference boundaries or model-layer progress. It must therefore recover the scope and progress of each inference from these process-local command streams before associating that inference with its SLO. Even then, an SLO alone cannot directly determine these controls: delaying command release leaves less time for execution, while assigned capacity changes the time required. The scheduler therefore needs capacity-dependent remaining time---the estimated completion time of unfinished work under each candidate allocation---to decide when GPU work advances and how much capacity it receives. This leads to the central question: \textit{How can we transparently translate per-inference SLOs into joint command-release and GPU-capacity decisions across independent processes?}

To enforce per-inference latency SLOs transparently across independent processes, we present \sysname, a spatio-temporal GPU scheduler that jointly controls command release and stream-scoped GPU capacity. \sysname follows a two-stage design: it first reconstructs inference-level execution state from process-local GPU command streams and then uses this state to coordinate scheduling across processes. In the first stage, the process-local shim intercepts GPU commands and buffers them in per-stream controlled command queues, preserving their submission order. The resulting ordered sequences allow \sysname to identify inference boundaries, track execution progress, and associate each active inference with its SLO. \sysname performs this recovery in the CUDA user-space layer without changing application or inference-backend execution paths. In the second stage, \sysname estimates each inference's capacity-dependent remaining time under candidate GPU-capacity assignments and compares these estimates with its remaining SLO budget. Based on these comparisons, a centralized Scheduler Service makes joint cross-process decisions about when each queue may release commands and how much GPU capacity it receives.
In summary, this paper makes the following contributions:
\begin{itemize}
    \item We design process-local, per-stream controlled command queues that preserve command order, allowing \sysname to identify inference boundaries, track progress, and associate each active inference with its SLO without changing existing application or inference-backend execution paths.
    \item We develop an estimator that combines each inference's recovered progress with capacity--latency profiles to estimate its remaining execution time under every candidate allocation, and an event-driven SLO scheduler that uses these estimates to coordinate command release and GPU-capacity assignment across independent processes.
    \item We implement \sysname on Jetson Orin and evaluate its end-to-end SLO performance in both latency-critical-only and mixed-workload cross-process colocations. The results show that \sysname improves deadline compliance over the evaluated baselines with modest runtime overhead.
\end{itemize}

The remainder of this paper is organized as follows. \autoref{sec:related} discusses related work and situates \sysname relative to existing GPU scheduling and DNN serving systems. \autoref{sec:motivation} motivates dynamic SLO-aware control and identifies the associated control and observability challenges. \autoref{sec:solution} presents \sysname's end-to-end control path, transparent inference management, and cross-process spatio-temporal scheduling. \autoref{sec:experiments} evaluates SLO performance, estimation accuracy, runtime overhead, and applicability to LLM serving, and \autoref{sec:conclusion} concludes the paper.

\section{Preliminaries and Related Work}
\label{sec:related}

\subsection{Execution Stack of Inference with NVIDIA GPUs.}

\begin{figure}[!t]
    \centering
    \includegraphics[width=\linewidth]{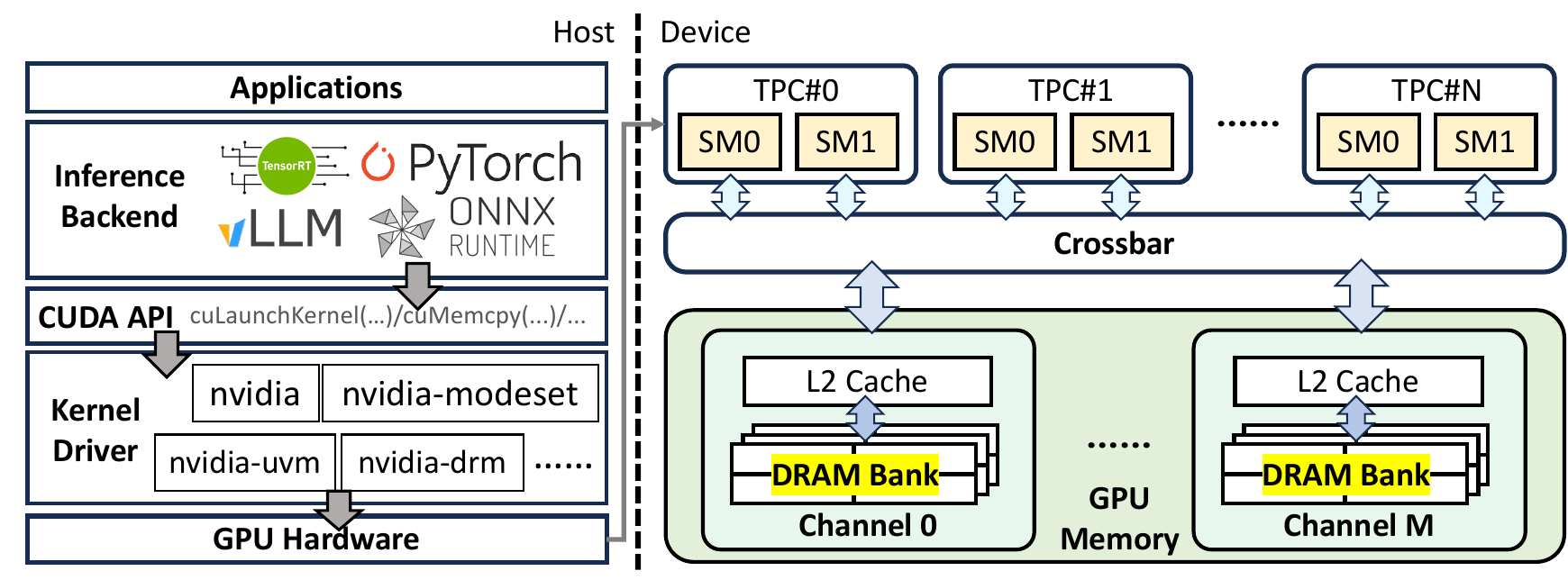}
    \caption{\textbf{GPU Inference Execution Stack and Control Points.} We show the full execution stacks of inference software and hardware. Scheduling systems coordinate requests or models at the application and inference-backend layer, control command launches along the CUDA submission path, or partition SM/TPC capacity on the device.}
    \label{fig:gpu-stack}
\end{figure}

GPU inference follows a top-down execution path that exposes control points at multiple layers. As shown in \autoref{fig:gpu-stack}, an AI-enabled application first loads and executes a model through an inference backend or serving runtime, such as TensorRT, PyTorch, ONNX Runtime, or vLLM. This software layer hides low-level GPU execution details from the application by mapping model execution to CUDA work, including stream-ordered kernel launches and memory transfers. The resulting CUDA work then passes through the user-space CUDA path and NVIDIA's kernel-driver modules before reaching the device. Finally, the GPU dispatches kernels to streaming multiprocessors (SMs), organized into texture processing clusters (TPCs) on the evaluated Jetson Orin~\cite{xsched_092_nvidia_2025_cudacprogramminggu,xsched_087_nvidia_2024_nvidiatensorrt,xsched_085_nvidia_2024_nvidiajetsonorin}.
Since NVIDIA has not yet provided the fine-grained spatial and temporal control primitives required for core binding, preemption, or customized scheduling policies, prior GPU resource schedulers act at different control points along this path. The first type is application-managed scheduling, which operates at the application or inference-backend layer to coordinate requests and models. The second type intervenes along the CUDA command path to control launch timing and order. The third type operates at the driver level and modifies the computing mask to partition compute capacity among concurrent workloads.

\subsection{Resource Scheduling on GPUs}

Prior GPU resource-scheduling systems relevant to concurrent inference differ along three orthogonal axes: where scheduling state is obtained, which GPU controls are exposed, and whether decisions are driven by latency objectives. Application- and model-level schedulers coordinate requests, models, or execution plans before GPU work enters the CUDA path. GPU-sharing mechanisms act closer to the device and use temporal control, spatial control, or both. SLO-aware scheduling is orthogonal to these layers: it supplies request-level latency targets that can guide any of these mechanisms. This organization distinguishes among the scheduling layer, control dimension, and scheduling signal. These distinctions structure both the comparison in \autoref{tab:prior-work-positioning} and the discussion that follows.

\begin{table*}[!t]
    \newcommand{\tabfull}{\textcolor{DegBest}{\ding{51}}}
    \newcommand{\tabhalf}{\halfcircle}
    \newcommand{\tabempty}{\textcolor{DegWorst}{\ding{55}}}
    \newcommand{\tabstack}[2]{\begin{tabular}[c]{@{}c@{}}#1\\#2\end{tabular}}
    \newcommand{\tablines}[2]{\begin{tabular}[c]{@{}c@{}}#1\\#2\end{tabular}}
    \caption{\textbf{Prior-System Capabilities.} Representative GPU scheduling and DNN serving approaches compared by SLO signal, temporal and spatial scheduling, and unmodified-path support.}
    \label{tab:prior-work-positioning}
    \centering
    \scriptsize
    \setlength{\tabcolsep}{2.6pt}
    \renewcommand{\arraystretch}{1.08}
    \begin{tabular}{@{}>{\centering\arraybackslash}m{0.13\textwidth}|>{\centering\arraybackslash}m{0.31\textwidth}|>{\centering\arraybackslash}m{0.10\textwidth}|>{\centering\arraybackslash}m{0.09\textwidth}|>{\centering\arraybackslash}m{0.09\textwidth}>{\centering\arraybackslash}m{0.09\textwidth}|>{\centering\arraybackslash}m{0.10\textwidth}@{}}
        \hline
        \multirow[c]{3}{=}[-0.25ex]{\centering\arraybackslash\textbf{Category}} &
        \multirow[c]{3}{=}[-0.25ex]{\centering\arraybackslash\textbf{System}} &
        \multirow[c]{3}{=}[-0.25ex]{\centering\arraybackslash\textbf{Year}} &
        \multicolumn{4}{c}{\textbf{SLO-Aware GPU Scheduling Capabilities}} \\
        \cline{4-7}
        & & &
        \multirow[c]{2}{=}[-0.25ex]{\centering\arraybackslash\textbf{SLO Signal}} &
        \multicolumn{2}{c|}{\textbf{Resource Scheduling}} &
        \multirow[c]{2}{=}[-0.25ex]{\centering\arraybackslash\textbf{Transparency}} \\
        \cline{5-6}
        & & & &
        \textbf{Temporal} &
        \textbf{Spatial} & \\
        \hline
        \tabstack{Application/Model}{Scheduling} &
        \tablines{Band~\cite{xsched_053_jeong_2022_bandcoordinatedmul}; Decentralized App Scheduling~\cite{sung_2023_decentralized}}{Squeezer~\cite{wang_squeezer_2025}} &
        \tablines{2022; 2023}{2025} &
        \tabhalf & \tabhalf & \tabhalf & \tabempty \\
        \hline
        \tabstack{Temporal}{Sharing} &
        \tablines{TimeGraph~\cite{xsched_060_kato_2011_timegraphgpuschedu}; GLoop~\cite{xsched_111_suzuki_2017_gloopaneventdriven}}{Pantheon~\cite{han_pantheon_2024}; XSched~\cite{shen_xsched_2025}} &
        \tablines{2011; 2017}{2024; 2025} &
        \tabhalf & \tabfull & \tabempty & \tabhalf \\
        \hline
        \tabstack{Spatial}{Sharing} &
        \tablines{FGPU~\cite{xsched_050_jain_2019_fractionalgpussoft}; Hardware Compute Partitioning~\cite{xsched_010_joshua_2023_hardwarecomputepar}}{Orion~\cite{xsched_109_strati_2024_orioninterferencea}} &
        \tablines{2019; 2023}{2024} &
        \tabempty & \tabempty & \tabfull & \tabhalf \\
        \hline
        \tabstack{Spatio-Temporal}{Sharing} &
        \tablines{Choi et al.~\cite{choi_spatiotemporal_2022}; FaST-GShare~\cite{gu_fastgshare_2023}}{SGDRC~\cite{zhang_sgdrc_2025}} &
        \tablines{2022; 2023}{2025} &
        \tabfull & \tabfull & \tabfull & \tabempty \\
        \hline
        \tabstack{SLO-Aware}{Scheduling} &
        \tablines{Paella~\cite{xsched_075_ng_2023_paellalowlatencymo}; UrgenGo~\cite{zhu_urgengo_2025}}{Clockwork~\cite{xsched_036_gujarati_2020_servingdnnslikeclo}; SHEPHERD~\cite{xsched_139_zhang_2023_shepherdservingdnn}} &
        \tablines{2023; 2025}{2020; 2023} &
        \tabfull & \tabfull & \tabempty & \tabhalf \\
        \hline
        \textbf{This Work} &
        \textcolor{DegBest}{\textbf{\sysname}} & -- &
        \tabfull & \tabfull & \tabfull & \tabfull \\
        \hline
    \end{tabular}
    \parbox{\textwidth}{\scriptsize\textit{Note:} \tabfull{}: direct support; \tabhalf{}: partial or indirect support; \tabempty{}: no primary support.}
\end{table*}

\myparagraph{Application- and Model-Level Scheduling.}
Application- and model-level schedulers use semantics available before CUDA work is emitted. Band coordinated multiple DNNs across heterogeneous mobile processors, while decentralized application-level scheduling adapted processor placement for co-running DNN applications on open mobile devices~\cite{xsched_053_jeong_2022_bandcoordinatedmul,sung_2023_decentralized}. Squeezer grouped operators across models and coordinated their parallel kernel execution for edge video analytics~\cite{wang_squeezer_2025}. These systems exploit model graphs, application choices, or framework-managed execution to coordinate workloads, but this visibility couples their scheduling logic to particular application or runtime representations.

\myparagraph{Temporal GPU Sharing.}
Temporal sharing determines when each client's GPU work may advance through ordering, throttling, or preemption. CUDA streams provide ordered queues and priority hints, while TimeGraph and GLoop schedule or consolidate competing GPU work and TGS throttles containers through adaptive rate control~\cite{xsched_092_nvidia_2025_cudacprogramminggu,xsched_060_kato_2011_timegraphgpuschedu,xsched_111_suzuki_2017_gloopaneventdriven,xsched_130_wu_2023_transparentgpushar}. Microsecond-scale preemption, Pantheon, and XSched provide finer-grained task or command control, while deadline-based scheduling, Paella, and UrgenGo use deadlines, resource occupancy, or urgency to prioritize and delay launches~\cite{xsched_039_han_2022_microsecondscalepr,han_pantheon_2024,shen_xsched_2025,xsched_016_capodieci_2018_deadlinebasedsched,xsched_075_ng_2023_paellalowlatencymo,zhu_urgengo_2025}. These systems differ in control granularity: container throttling regulates admission over intervals, stream priorities bias ready work, and command-level schedulers suspend and resume work at finer boundaries. These mechanisms improve responsiveness, but without spatial allocation they do not determine how much compute capacity released work receives.

\myparagraph{Spatial GPU Sharing.}
Spatial sharing determines how much device capacity concurrently executing clients may use. NVIDIA MPS and Green Contexts expose process- or context-level compute partitioning, while hardware compute partitioning, FGPU, and elastic kernels divide or reserve compute and memory resources~\cite{nvidia_mps_2026,nvidia_green_contexts_2026,xsched_010_joshua_2023_hardwarecomputepar,xsched_050_jain_2019_fractionalgpussoft,xsched_100_pai_2013_improvinggpgpuconc}. Orion uses operator profiles and interference information to admit compatible kernels into otherwise idle compute or memory capacity~\cite{xsched_109_strati_2024_orioninterferencea}. These systems also differ in allocation granularity: MPS and Green Contexts constrain process- or context-level shares, whereas mask- and kernel-based mechanisms assign capacity at finer execution scopes. These mechanisms improve utilization or isolation, but a capacity partition or colocation decision alone does not determine which inference should wait or advance as its slack changes.

\myparagraph{Spatio-Temporal GPU Sharing.}
Spatio-temporal sharing coordinates admission or preemption with capacity allocation. Choi et al. created configurable virtual GPUs, termed gpulets, and jointly explored batch size, temporal sharing, and spatial partitioning for multi-model servers. FaST-GShare provided temporal and spatial isolation for serverless inference~\cite{choi_spatiotemporal_2022,gu_fastgshare_2023}. SGDRC combined latency-sensitive and best-effort kernel queues and preemption with dynamic TPC and VRAM-channel allocation~\cite{zhang_sgdrc_2025}. These systems rely on one or more of the following: managed serving or FaaS abstractions, offline profiles, and compiled or transformed kernels. They therefore assume deployment environments that differ from the unmodified multi-process inference setting considered here.

\myparagraph{SLO-Aware Scheduling.}
SLO-aware scheduling supplies request-level latency objectives that guide temporal, spatial, or joint control mechanisms. Deadline-based scheduling, Paella, and UrgenGo prioritize or dispatch GPU work using deadlines, end-to-end objectives, or inferred urgency~\cite{xsched_016_capodieci_2018_deadlinebasedsched,xsched_075_ng_2023_paellalowlatencymo,zhu_urgengo_2025}. Clockwork, SHEPHERD, and edge SLO scheduling use prediction, planning, batching, profiling, or layer decomposition to meet request-level latency targets~\cite{xsched_036_gujarati_2020_servingdnnslikeclo,xsched_139_zhang_2023_shepherdservingdnn,xsched_105_seowonik_2021_sloawareinferences}. These systems show the value of request-level objectives, but obtain scheduling state through managed queues, runtime integration, or other intrusive manners.

\myparagraph{\sysname Positioning.}
Taken together, prior work provides request-level signals and temporal, spatial, or joint control. These systems, however, leave a gap for SLO-aware coordination across independent processes: temporal-only mechanisms do not determine the GPU capacity received by released work, spatial-only mechanisms do not determine when an inference should wait or advance as its slack changes, and representative spatio-temporal or SLO-aware designs depend on managed serving abstractions, runtime integration, or transformed execution paths. \sysname addresses this gap by recovering per-inference scope and progress from stream-visible commands and using this recovered state to estimate remaining time under candidate GPU-capacity assignments. Unlike priority- or interference-only signals, these remaining-time estimates evolve with both execution progress and candidate allocation, allowing the scheduler to assess capacity-conditioned deadline feasibility as each inference advances. By comparing these estimates with each inference's remaining SLO budget, \sysname jointly controls command release and stream-scoped GPU capacity across processes without modifying inference backends.

\section{Motivation}
\label{sec:motivation}

Enforcing per-inference SLOs across independent processes requires both effective control over GPU execution and the request-level state needed to choose appropriate control actions. These requirements lead to two challenges.

\begin{figure*}[!t]
    \centering
    \begin{minipage}[b][][b]{0.36\textwidth}
        \centering
        \includegraphics[width=\linewidth]{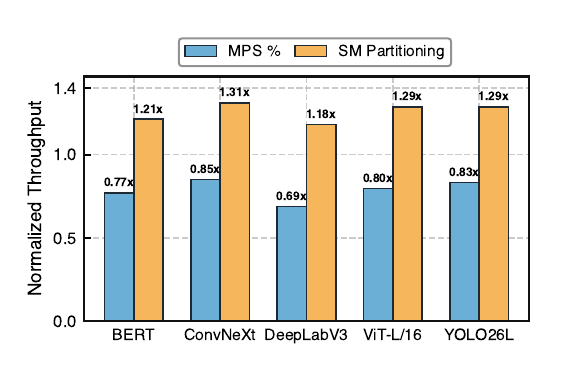}
        \captionof{figure}{\textbf{Cross-Process Throughput.} Two TensorRT replicas, normalized to Raw CUDA.}
        \label{fig:resource-partition-throughput}
    \end{minipage}
    \hfill
    \begin{minipage}[b][][b]{0.62\textwidth}
        \centering
        \includegraphics[width=\linewidth]{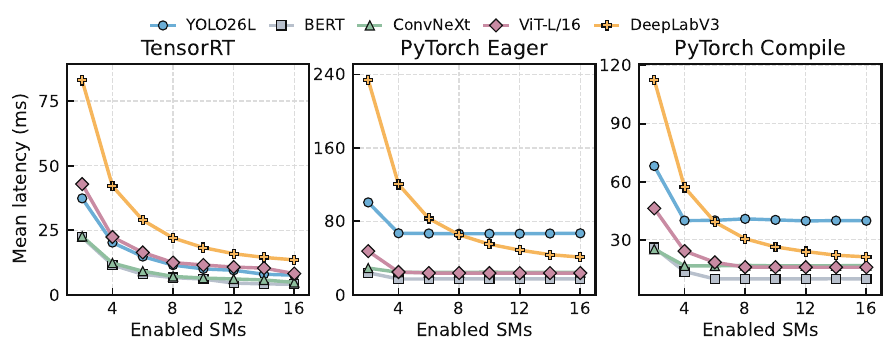}
        \captionof{figure}{\textbf{Capacity--Latency Profiles.} Mean inference latency versus allocated SMs across five models and three inference backends.}
        \label{fig:resource-sm-latency}
    \end{minipage}
\end{figure*}

\myparagraph{Challenge 1: Cross-Process Joint Control.}
Spatial control must support flexible GPU-capacity allocation across independent inference processes without sacrificing the throughput benefits of concurrent execution. CUDA Green Contexts provide explicit SM partitioning for concurrent workloads within a process, but do not themselves coordinate non-overlapping partitions across independent processes~\cite{nvidia_green_contexts_2026,nvidia_holoscan_green_contexts_2026}. MPS supports cross-process sharing, yet its uniform per-process active-thread limits are set at client startup and remain fixed~\cite{nvidia_mps_2026}. \autoref{fig:resource-partition-throughput} compares equal MPS active-thread limits with explicit TPC partitioning for two TensorRT replicas. Relative to unmanaged concurrent execution, the percentage-limited configuration achieves normalized aggregate throughput of 0.69--0.85 (a 15--31\% loss), whereas explicit TPC partitioning achieves 1.18--1.31 across the measured models. These results motivate flexible cross-process spatial control that preserves the throughput benefits of explicit SM partitioning.

\begin{figure}[!t]
    \centering
    \includegraphics[width=0.95\linewidth]{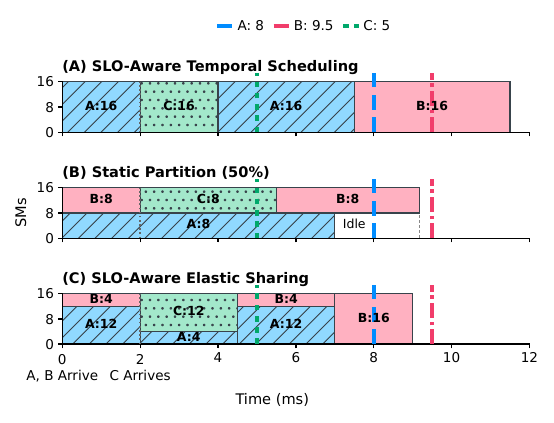}
    \caption{\textbf{SLO-Aware Elastic Sharing.} C takes priority on arrival at 2\,ms. All schedules use the same deadline order; only (C) combines it with elastic capacity allocation.}
    \label{fig:slo-allocation-example}
\end{figure}

Implementing this spatial control across processes requires capacity updates to be coordinated with command release. CUDA submissions are asynchronous: stopping further submissions does not stop commands already issued, and a new capacity assignment affects only subsequent launches. These outstanding commands can therefore delay resource reassignment even after the scheduler has made a new decision. The challenge is therefore to coordinate command release and spatial allocation across independent inference processes while retaining the throughput benefits of explicit SM partitioning.

\myparagraph{Challenge 2: SLO-Aware Observability.}
Given these controls, the scheduler must determine which requests can wait and how much capacity each advancing request needs. \autoref{fig:resource-sm-latency} shows that inference latency depends nonlinearly on the number of allocated SMs and that the response differs across models and backends. Some configurations benefit from additional SMs over a broad range, whereas others reach a latency plateau at relatively small allocations. Consequently, the same capacity increase can yield substantially different latency reductions, and capacity cannot be translated into completion time using a common scaling rule across workloads. SLO-aware decisions require estimates that account for each workload's response to the candidate allocation. To illustrate how these estimates can inform scheduling decisions, \autoref{fig:slo-allocation-example} compares temporal-only scheduling (A), fixed 50\% capacity quotas (B), and elastic sharing (C) for the same requests and deadline order. Temporal-only scheduling misses request B's deadline, whereas fixed quotas leave request C too slow even without waiting. Elastic sharing uses capacity-dependent completion estimates to coordinate command release and allocations as requests arrive and complete, allowing all three requests to meet their deadlines.

However, it is challenging to determine how much GPU capacity each inference needs to finish its remaining work before its deadline as the CUDA command layer does not exposes neither inference boundaries nor request-level progress. To achieve our goal, it is necessary to recover the scope and progress of each inference and obtain timely, low-overhead estimates of its capacity-dependent remaining time without backend-specific instrumentation.

\section{\sysname Design}
\label{sec:solution}

\begin{figure}[!t]
    \centering
    \includegraphics[width=\linewidth]{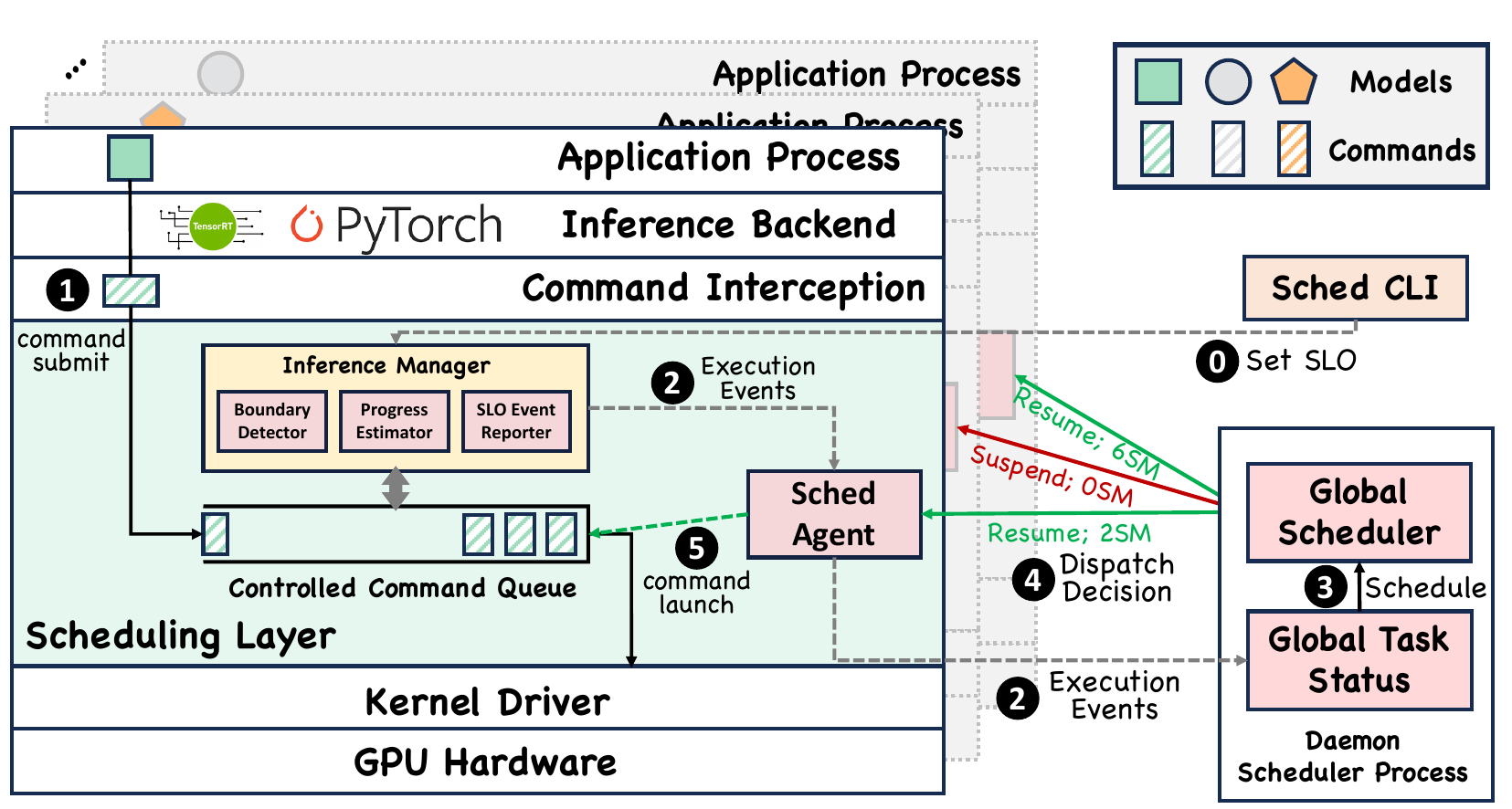}
    \caption{\textbf{Control Path.} The Inference Manager converts queue observations into SLO events, whereas the Scheduler Service returns joint release decisions and capacity assignments.}
    \label{fig:design-overview}
\end{figure}

\autoref{fig:design-overview} shows \sysname's end-to-end control path, which separates process-local command control from global cross-process scheduling. To address cross-process joint control (Challenge 1), spatio-temporal execution control (\S\ref{sec:spatio-temporal-control}) establishes control by redirecting the commands to controlled queues and coordinates queue suspension and resumption with stream-scoped capacity updates. To address SLO-aware observability (Challenge 2), we first identify recurring command sequences across inference invocations (\S\ref{sec:inference-management}) to recover inference boundaries, then track per-inference progress and estimate remaining time under candidate capacities. With estimated remaining times, Event-driven SLO scheduling (\S\ref{sec:event-driven-slo-scheduling}) then uses them to jointly decide command release and capacity allocation across processes, completing the coordination across processes.

In the CLI-based path shown in the figure, the flow begins as follows: \flowstep{0}\nobreak\hspace{0.15em}the \sysname command-line interface (CLI) communicates the target SLO of an inference to the process-local shim; \flowstep{1}\nobreak\hspace{0.15em}as the application and its inference backend submit stream-ordered CUDA work, the shim intercepts each command and appends it to the corresponding controlled command queue; \flowstep{2}\nobreak\hspace{0.15em}the Inference Manager recovers inference boundaries, estimates capacity-dependent remaining time from queue progress, and reports scheduling-relevant execution events through the Sched Agent. Using this recovered state, \flowstep{3}\nobreak\hspace{0.15em}the Scheduler Service updates its global queue view and compares remaining-time estimates with remaining SLO budgets to jointly determine command release and capacity allocation across processes under the shared GPU capacity constraint; \flowstep{4}\nobreak\hspace{0.15em}the service dispatches per-queue command-release and GPU-capacity decisions to the Sched Agents; and \flowstep{5}\nobreak\hspace{0.15em}each agent applies its decisions so that runnable queues launch admitted commands under their assigned capacity through the original driver path. Subsequent execution events return to step~\flowstep{2}, closing the control loop. The following subsections present spatio-temporal execution control, inference management, event-driven SLO scheduling, and SLO configuration.

\subsection[Spatio-Temporal Execution Control]{Spatio-Temporal Execution Control}
\label{sec:spatio-temporal-control}

To coordinate command release with stream-scoped capacity updates, \sysname must retain control over commands before they become outstanding GPU work. \sysname therefore associates each managed CUDA stream with a process-local controlled command queue. The queue exposes pending work and preserves stream order, while the original CUDA stream remains the execution target. \sysname populates this queue through command interception and buffering, and drains it through progressive command launching, which bounds outstanding GPU work without serializing command execution.

\myparagraph{Command Interception and Buffering.}
\sysname interposes on stream-ordered CUDA calls issued to each managed stream. Instead of immediately forwarding such a call, the shim creates a command record and appends it to the corresponding controlled command queue. Because submission to the CUDA driver may occur after the intercepted call returns, the record owns the transient launch state required later; for a kernel command, it deep-copies the argument values and launch configuration. The queue also records other stream-ordering operations, such as asynchronous memory operations and event dependencies, so that deferred submission preserves the order originally observed by CUDA. Calls on unmanaged streams bypass the queue and continue through the original driver path. The resulting buffer is therefore an ordered, host-side backlog of deferred command records through which the scheduler controls future submissions; released commands still execute on the original CUDA stream.

\begin{figure}[!t]
    \begin{minipage}{\columnwidth}
    \refstepcounter{algorithm}
    \label{alg:progressive-launch}
    \noindent{\textbf{Algorithm~\thealgorithm:} Progressive Command Launching}
    \begin{paperpseudocode}[emph={submit,worker_thread,sync,pause,launch},emphstyle=\color{black}\bfseries\upshape]
void submit(q, cmd, queue_limit)
1   while pending_count(q) >= queue_limit do
2       block()
3   push_pending(q, cmd)

void worker_thread(q, inflight_limit)
4   while true do
5       if inflight_count(q) >= inflight_limit then
6           mid = inflight_middle(q)
7           sync(q.stream, mid)
8           retire_completed(q)
9       cmd = pop_pending(q)
10      while q.mode == SUSPENDED do
11          pause()
12      launch(q.stream, cmd)
13      append_inflight(q, cmd)
    \end{paperpseudocode}
    \end{minipage}
\end{figure}

\myparagraph{Progressive Command Launching.}
Keeping all commands pending would preserve host control but leave the GPU underutilized, whereas releasing the entire queue would allow future work to escape subsequent scheduling decisions. Synchronizing after every release is also unsuitable because it serializes host-side submission with GPU execution and repeatedly stalls their asynchronous pipeline. Algorithm~\ref{alg:progressive-launch} balances these extremes. The \texttt{queue\_limit} bounds the pending buffer, while the \texttt{inflight\_limit} bounds the commands already released to CUDA. The launch worker issues commands in order while the queue is runnable. Once the in-flight limit is reached, it waits for the middle command, retires the completed prefix, and resumes launching. Suspending the queue stops further releases, leaving only the bounded in-flight prefix to drain. Progressive command launching therefore overlaps command submission with GPU execution while limiting the outstanding work that delays a new scheduling decision. Because the same launch window takes longer to drain when fewer TPCs are available, \sysname uses a smaller window for lower-capacity streams to preserve control responsiveness under dynamic spatial allocation.

\myparagraph{Temporal and Spatial Operations.}
Meeting an SLO requires controlling both when a queue may make progress and how much GPU capacity its released commands receive. Temporal control can withhold future command releases, but it cannot differentiate the execution rates of queues that remain runnable. Spatial control can differentiate those rates, but it cannot prevent a queue from continuing to release commands. \sysname therefore combines a temporal queue state with a spatial capacity assignment. Both controls operate in the process-local command path, preserving the application's CUDA stream interface and leaving the inference backend unchanged.

A temporal operation places a controlled command queue in either the runnable or suspended state. Suspending a queue pauses its launch worker, preventing additional buffered commands from reaching CUDA. Commands already released to the CUDA stream are not interrupted; they continue to completion as a bounded in-flight prefix. Before restarting the launch worker on resume, \sysname waits for this prefix to drain. The worker then continues releasing buffered commands in stream order. Temporal control therefore governs future command release rather than preempting already submitted GPU work, while progressive command launching bounds the work that can remain outstanding after suspension.

A spatial operation implements the explicit partitioning motivated in \autoref{sec:motivation} by assigning a TPC count to each runnable queue. On all NVIDIA GPUs, each TPC contains two SMs. The Scheduler Service determines each spatial allocation and converts the assigned TPC count into a concrete allow mask for the corresponding queue. The process-local agent installs this mask on the queue's CUDA stream through \texttt{libsmctrl}, restricting kernels launched after the update to the selected TPCs~\cite{xsched_010_joshua_2023_hardwarecomputepar}. When a suspended queue receives a new allocation, \sysname installs the mask before resuming command release, ensuring that newly released work executes under the updated capacity.

\subsection{Inference Management}
\label{sec:inference-management}

The execution controls in \S\ref{sec:spatio-temporal-control} determine whether a CUDA stream can advance and how much GPU capacity it receives. Choosing these actions to meet per-inference SLOs requires knowing which inference is executing and how much work remains. The process-local Inference Manager provides this state through three functions. First, it associates the configured SLO with a recurring inference and identifies the start and end of each invocation. Second, it estimates the execution time of the unfinished inference under each candidate TPC count. Third, it compares these estimates with the remaining SLO budget to derive the minimum feasible capacity and the inference's current feasibility state. The following paragraphs describe these functions in turn.

\begin{figure*}[!t]
    \centering
    \begin{minipage}[b][][b]{0.33\textwidth}
        \centering
        \includegraphics[width=\linewidth]{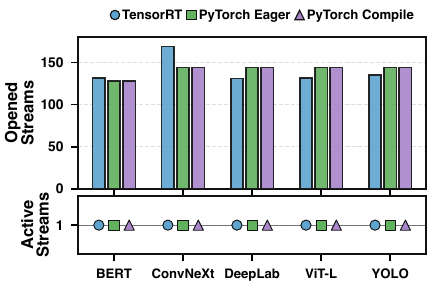}
        \captionof{figure}{\textbf{Stream Scope.} Each evaluated model/backend pair actively launches inference work on one stream despite opening many streams.}
        \label{fig:design-active-streams}
    \end{minipage}
    \hfill
    \begin{minipage}[b][][b]{0.66\textwidth}
        \centering
        \includegraphics[width=\linewidth]{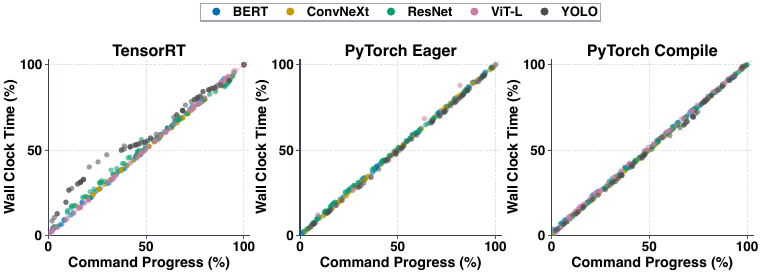}
        \captionof{figure}{\textbf{Command Progress as a Time Proxy.} Completed-command ratio generally tracks wall-clock progress across the evaluated model/backend pairs.}
        \label{fig:design-hwcmd-linearity}
    \end{minipage}
\end{figure*}

\myparagraph{Inference Recognition and SLO Binding.}
In the CLI-based control path, the \sysname command-line interface configures a latency target for a recurring inference in the target process. As the target is specified for a process, \sysname associates it with the stream that carries the recurring inference. Each evaluated model/backend pair submits inference work through only one active stream, although the backend may create many streams (\autoref{fig:design-active-streams}). \sysname selects the stream with the most submitted hardware commands.

Having identified the active stream, \sysname must recover the boundaries of individual inference invocations from its continuous command stream. For the recurring workloads targeted by \sysname, each invocation produces the same ordered sequence of hardware-command submissions. The Boundary Detector exploits this recurrence through a learning--tracking state machine. At the ingress to the selected stream's controlled command queue, the detector maps each submitted command to a command-identity hash provided by the interception layer. During learning, the detector searches the recent hash stream for an exactly repeated cycle and places the cycle boundary after the largest average inter-command gap. Once the detector has successfully identified the recurring pattern, it enters the tracking state, matches incoming hashes against the learned cycle, and emits inference-start and inference-end events to the scheduler. The Boundary Detector thereby enables \sysname to identify the start and end of each inference invocation and transparently bind the configured SLO to that invocation.

\myparagraph{Capacity-Dependent Remaining-Time Estimation.}
Recognizing an inference identifies the commands belonging to the current invocation, but it does not determine whether those commands should be released or how many TPCs they require. Both decisions depend on whether the unfinished work can complete within the remaining SLO budget. Delaying command release reduces this budget, whereas changing the TPC allocation changes the execution time of the unfinished work. \sysname captures this coupling through \emph{capacity-dependent remaining time}: the estimated time required to complete the current inference under each candidate TPC count.

To obtain the request-level estimates motivated in \autoref{sec:motivation}, \sysname needs a measure of unfinished work and its execution time under candidate capacities. Recovering model-layer progress would require backend-specific instrumentation, whereas profiling every command at every candidate capacity would incur substantial measurement overhead and require extensive runtime state. \sysname instead combines two aggregate signals available to the process-local agent: command progress and a capacity--latency profile.

Across the evaluated model/backend pairs, the cumulative fraction of completed hardware commands generally tracks the fraction of elapsed inference time (\autoref{fig:design-hwcmd-linearity}). \sysname uses this completed-command fraction as a proxy for inference progress. Let $\widehat{p}(t)\in[0,1]$ denote the completed-command fraction at time $t$, and let $\widehat{L}(c)$ denote the estimated total inference latency with $c$ TPCs. The Progress Estimator computes
\begin{equation}
    \widehat{R}(c,t)
    =
    \left(1-\widehat{p}(t)\right)\widehat{L}(c),
    \label{eq:remaining-time}
\end{equation}
where $\widehat{R}(c,t)$ denotes the estimated execution time of the unfinished inference under candidate capacity $c$. The factor $1-\widehat{p}(t)$ approximates the unfinished fraction of the inference, while $\widehat{L}(c)$ converts this fraction into execution time under the candidate capacity. A candidate TPC count is feasible when $\widehat{R}(c,t)$ does not exceed the remaining SLO budget.
To update $\widehat{p}(t)$ during execution without evaluating progress after every hardware command, \sysname places lightweight progress checkpoints at selected positions along the learned command sequence. Each checkpoint corresponds to a known command position within the current invocation. When execution reaches a checkpoint, the estimator computes $\widehat{p}(t)$ as the ratio of completed hardware commands to the learned command count and updates its observed progress rate. Between checkpoints, it extrapolates progress using the most recently observed rate. Offline capacity--latency profiles initialize $\widehat{L}(c)$, while measurements from completed inferences refine the profile at the TPC counts observed during execution. The estimator constrains $\widehat{L}(c)$ to be non-increasing in $c$ and interpolates profile values at unobserved interior TPC counts. Because $\widehat{p}(t)$ is derived from command progress and $\widehat{L}(c)$ is learned from empirical latency measurements, \sysname treats $\widehat{R}(c,t)$ as a scheduling estimate rather than an exact completion-time prediction. These capacity-indexed estimates provide the inference-level state used by the global scheduler to evaluate candidate allocations.

\subsection{Event-Driven SLO Scheduling}
\label{sec:event-driven-slo-scheduling}

Capacity-dependent remaining-time estimates characterize each inference's requirements but do not resolve cross-process contention. The minimum feasible allocations of several latency-critical (LC) queues may collectively exceed the $C$ available TPCs, and a queue assigned no capacity must stop releasing commands. Admission and capacity allocation must therefore be coordinated using a global view. Yet invoking the Scheduler Service after every hardware command would repeat decisions while feasibility is unchanged, whereas invoking it only at inference boundaries would miss requirement changes revealed by execution progress. \sysname instead replans upon Begin and End events and whenever a progress checkpoint changes the minimum feasible TPC count, as summarized in Algorithm~\ref{alg:event-driven-spatial-scheduling}.

On the client side, upon detecting a Begin or Progress event, the process-local reporter evaluates the remaining-time vector over all $C$ candidate TPC counts. It records the smallest count that fits the remaining SLO budget as \texttt{min\_tpcs}. Throughout the algorithm, $C+1$ denotes that no candidate count is feasible. Begin and End events are always sent. A Progress event is sent only when \texttt{changed} detects that \texttt{min\_tpcs} differs from its last reported value. This event-filtering policy reduces redundant event reports and thereby avoids unnecessary invocations of the Scheduler Service.

At the scheduler service side, the service separates active queues into \texttt{lc\_queues} and \texttt{be\_queues}. It orders \texttt{lc\_queues} by increasing absolute deadline. BE queues are not ordered by priority and instead share residual capacity round-robin after all active LC queues receive their minimum feasible allocations.
\begin{figure}[!t]
    \begin{minipage}{\columnwidth}
    \refstepcounter{algorithm}
    \label{alg:event-driven-spatial-scheduling}
    \noindent{\textbf{Algorithm~\thealgorithm:} Event-Driven Spatial Scheduling}
    \begin{paperpseudocode}[mathescape=true,emph={report,schedule},emphstyle=\color{black}\bfseries\upshape]
# SLO Event Reporter (application process)
void report(q, type)
1   e = (q, type, deadline[q])
2   if type is Begin or Progress then
3       for c = 1,...,C do
4           e.remaining[c] = R_hat(c, now)
5       e.min_tpcs = C+1
6       for c = 1,...,C do
7           if e.remaining[c] <= deadline[q] - now then
8               e.min_tpcs = c
9               break
10  if type is Begin or End then
11      send(e)
12  else if changed(e.min_tpcs) then
13      send(e)

# Scheduler Service (daemon process)
void schedule(e)
14  update queue state with e
15  lc_queues = active_queues(LC)
16  be_queues = active_queues(BE)
17  order lc_queues by increasing deadline
18  for q $\in$ lc_queues $\cup$ be_queues do
19      A[q] = 0

# Phase 1: Reserve LC Capacity
20  for q $\in$ lc_queues do
21      required = C+1
22      for c = 1,...,C do
23          if e_q.remaining[c] <= deadline[q] - now then
24              required = max(e_q.min_tpcs, c)
25              break
26      if sum(A) + required > C then
27          break
28      A[q] = required

# Phase 2: Assign Residual Capacity
29  if some q $\in$ lc_queues has A[q] = 0 then
30      R = {q $\in$ lc_queues $\mid$ A[q] > 0}
31      if R = $\varnothing$ then
32          R = {lc_queues[1]}
33  else
34      if be_queues $\ne \varnothing$ then
35          R = be_queues
36      else
37          R = lc_queues
38  distribute C - sum(A) TPCs round-robin over R
39  dispatch(A)
    \end{paperpseudocode}
    \end{minipage}
\end{figure}
The output $A[q]=0$ denotes suspension, whereas $A[q]>0$ denotes execution under an assigned, non-overlapping TPC mask. Because time continues to elapse after an event is produced, Phase~1 rechecks the stored remaining-time vector against the current budget and uses the larger of the reported and refreshed requirements. It processes \texttt{lc\_queues} in earliest-deadline order and reserves each requirement until the next queue is infeasible or no longer fits. Under overload, Phase~2 distributes residual TPCs round-robin among the LC queues already admitted, or to the earliest-deadline LC queue if none was admitted. Otherwise, it assigns residual TPCs to active BE queues, or distributes them among LC queues when no BE work is present. This separation makes LC feasibility reservations precede residual-capacity utilization: BE receives residual capacity only after every LC requirement fits, while overload capacity remains with LC work. After determining the TPC allocation plan, the Scheduler Service dispatches each $A[q]$ to the corresponding process-local Sched Agent. Each agent then applies the associated command-release and TPC-mask decisions.

\subsection{Transparent SLO Configuration}
\label{sec:transparent-integration}

\sysname supports two ways to configure inference SLOs while leaving inference backends unchanged: a Python annotation that wraps the inference call, and a CLI command that requires no application changes.

\myparagraph{Use Case 1: Python Annotation.} For Python applications, developers can wrap an inference call in \texttt{elasticsched.slo(t)}, where \texttt{t} is the latency target in milliseconds. The following example declares a 20\,ms SLO. The runtime automatically identifies the inference stream and associates the target with the annotated inference, leaving the backend inference code and existing application logic unchanged.

\noindent\begin{minipage}{\columnwidth}
\begin{papercode}[language=Python,morekeywords={with}]
import elasticsched

# Run inference with a 20 ms SLO.
with elasticsched.slo(20):
    output = model(inputs)
\end{papercode}
\end{minipage}
\par\smallskip

\myparagraph{Use Case 2: Transparent Configuration.} Users configure an existing application without changing its code by specifying a PID and latency target through the CLI. The command below assigns a 20\,ms target to the identified process. The runtime detects its inference stream and binds the target to successive inference instances, enabling SLO-aware scheduling without intrusive modification.
\begin{papercode}[language=bash]
# Set a 20 ms SLO for the target process.
elasticsched set <PID> 20ms
\end{papercode}

\section{Experiments}
\label{sec:experiments}

\subsection{Experimental Setup}

\myparagraph{Implementation and Testbed.}
The \sysname implementation uses C++17 and CUDA~12.6. The process-local runtime is loaded into each application through \texttt{LD\_PRELOAD} and intercepts CUDA operations for kernel launches, event management, and stream synchronization. A separate Scheduler Service coordinates command release and TPC allocation across application processes. The implementation comprises approximately 9,700 lines of code (LoC), of which roughly 7,900 LoC belong to the core process-local runtime. All experiments run on an NVIDIA Jetson Orin GPU with 16 SMs organized into eight TPCs~\cite{xsched_085_nvidia_2024_nvidiajetsonorin}. We configure the platform in MAX power mode and lock the CPU and GPU frequencies at 1.8~GHz and 1.3~GHz, respectively. Unless otherwise specified, we use the same settings for all evaluated policies.

\myparagraph{Workloads and Metrics.}
We construct six multi-DNN workloads in two categories, as summarized in \autoref{tab:eval-scenarios}. The first category comprises three latency-critical workloads (LC1--LC3), each combining two to four applications whose requests are subject to deadlines. Across the six workloads, we include models and tasks spanning object detection, image classification, vision transformers, language inference, and semantic segmentation. These workloads use TensorRT, PyTorch eager execution, and PyTorch compiled execution~\cite{xsched_087_nvidia_2024_nvidiatensorrt,paszke_pytorch_2019,ansel_pytorch2_2024}. For LC1--LC3, our primary metric is the \emph{deadline hit rate}, defined as the fraction of latency-critical requests that meet their deadlines.
\begin{table}[!t]
    \caption{\textbf{Benchmark workload configurations.} Colors distinguish latency-critical (LC) and best-effort (BE) workloads. \emph{Model@$r$} denotes execution at a target rate of $r$~Hz, whereas \emph{Model@Max} denotes execution at the maximum achievable rate.}
    \centering
    \label{tab:eval-scenarios}
    \scriptsize
    \setlength{\tabcolsep}{2pt}
    \newcommand{\lcworkload}[1]{\textcolor{SecondBlue}{#1}}
    \newcommand{\beworkload}[1]{\textcolor{ImproveGreen}{#1}}
    \newcommand{\benchmarkcell}[1]{\begin{tabular}[c]{@{}c@{}}\raisebox{-0.35ex}{\texttt{#1}}\end{tabular}}
    \newcommand{\workloadsep}{\\[-0.15em]\multicolumn{1}{@{}c@{}}{\textcolor{black!35}{\rule{0.54\linewidth}{0.25pt}}}\\[-0.15em]}
    \newcommand{\workloadcell}[1]{\begin{tabular}[c]{@{}c@{}}#1\end{tabular}}
    \begin{tabular}{@{}>{\centering\arraybackslash}m{0.16\linewidth}>{\centering\arraybackslash}m{0.16\linewidth}>{\centering\arraybackslash}m{0.62\linewidth}@{}}
        \toprule
        Category & Benchmark & Workloads \\
        \midrule
        \multirow{3}{=}{\centering\raisebox{-4.5em}[0pt][0pt]{\shortstack{Latency\\Critical}}} & \benchmarkcell{LC1} & \workloadcell{\lcworkload{YOLO26-L@60}\\\lcworkload{DeepLabV3@45}} \\
        \cmidrule(lr){2-3}
        & \benchmarkcell{LC2} & \workloadcell{\lcworkload{YOLO26-L@50}\\\lcworkload{ConvNeXt-Base@60}\\\lcworkload{DeepLabV3@40}} \\
        \cmidrule(lr){2-3}
        & \benchmarkcell{LC3} & \workloadcell{\lcworkload{YOLO26-L@40}\\\lcworkload{ConvNeXt-Base@60}\\\lcworkload{DeepLabV3@40}\\\lcworkload{ViT-L/16@25}} \\
        \midrule
        \multirow{3}{=}{\centering\raisebox{-5.3em}[0pt][0pt]{\shortstack{LC-BE\\Colocation}}} & \benchmarkcell{Mix1} & \workloadcell{\lcworkload{YOLO26-L@35}\workloadsep\beworkload{DeepLabV3@Max}} \\
        \cmidrule(lr){2-3}
        & \benchmarkcell{Mix2} & \workloadcell{\lcworkload{YOLO26-L@30}\\\lcworkload{BERT-Base@35}\workloadsep\beworkload{DeepLabV3@Max}} \\
        \cmidrule(lr){2-3}
        & \benchmarkcell{Mix3} & \workloadcell{\lcworkload{YOLO26-L@20}\\\lcworkload{BERT-Base@30}\\\lcworkload{ConvNeXt-Base@20}\workloadsep\beworkload{DeepLabV3@Max}} \\
        \bottomrule
    \end{tabular}
\end{table}
The second category comprises Mix1--Mix3, each of which combines one to three latency-critical applications with a colocated best-effort application that continuously submits inference requests at its maximum rate. For these workloads, we jointly report the deadline hit rate for latency-critical applications and best-effort throughput, measured in queries per second, to characterize the tradeoff between SLO protection and useful GPU utilization. For the LLM-colocation experiment, we report the foreground deadline hit rate and the LLM's prefill and decode throughput, measured in tokens per second.

\myparagraph{Compared Policies.}
We compare \sysname against four baselines, all of which support transparent scheduling without requiring modifications to applications or inference backends. \emph{Raw CUDA} is the default unmanaged CUDA execution, in which applications execute concurrently without external command-release or GPU-capacity control. \emph{MPS} applies a fixed, equal per-process cap through \texttt{CUDA\_MPS\_ACTIVE\_THREAD\_PERCENTAGE}, without command-release control or dynamic reallocation.  \emph{kEDF} and \emph{kSlack} are temporal baselines implemented using XSched~\cite{shen_xsched_2025}. They prioritize applications by earliest deadline and least slack, respectively, and use XSched's suspend/resume mechanism to control which applications may issue GPU work, without adjusting their spatial GPU allocations. \sysname is our full policy, which jointly controls command release and per-stream GPU capacity allocation.

\subsection{Latency-Critical SLO Hit Rate (RQ1)}

RQ1 asks whether coordinating command release with GPU-capacity allocation improves deadline compliance for colocated latency-critical inference. We evaluate this question on LC1--LC3 under all-TensorRT and mixed-backend configurations, and on LC1 variants spanning TensorRT, PyTorch Eager, and PyTorch Compile.

\begin{figure*}[!t]
    \centering
    \begin{minipage}[b][][b]{0.32\textwidth}
        \centering
        \includegraphics[width=\linewidth]{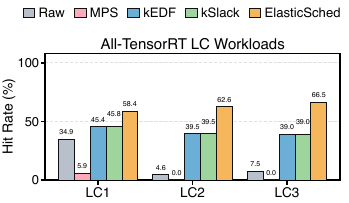}
        \captionof{figure}{\textbf{TensorRT Workloads.} Deadline hit rate on LC1--LC3 across varied scheduling policies.}
        \label{fig:eval-lc-single-backend}
    \end{minipage}
    \hfill
    \begin{minipage}[b][][b]{0.32\textwidth}
        \centering
        \includegraphics[width=\linewidth]{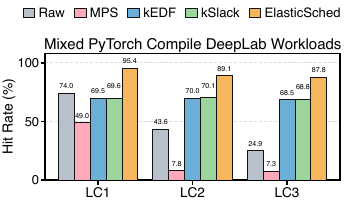}
        \captionof{figure}{\textbf{Mixed-Backend Workloads.} Deadline hit rate when DeepLab uses PyTorch Compile.}
        \label{fig:eval-lc-compile-backend}
    \end{minipage}
    \hfill
    \begin{minipage}[b][][b]{0.32\textwidth}
        \centering
        \includegraphics[width=\linewidth]{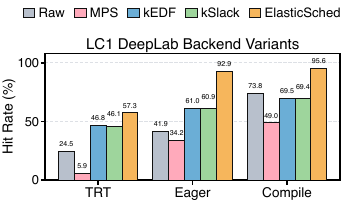}
        \captionof{figure}{\textbf{LC1 Workload Variants.} Deadline hit rate across LC1 variants with different DeepLab backends.}
        \label{fig:eval-lc-mixed-backend}
    \end{minipage}
\end{figure*}

\myparagraphul{All-TensorRT Workloads.}
We first evaluate \sysname on the all-TensorRT LC1--LC3 workloads, which contain two, three, and four latency-critical applications, respectively. Equal-share MPS applies the fixed cap associated with each workload's tenant count. For kEDF and kSlack, we report the highest deadline hit rate obtained over $k\in\{2,3,4\}$, giving each temporal policy its best evaluated configuration. We pool the MPS, kEDF, kSlack, and \sysname results across three 15-second runs and retain Raw CUDA as an unmanaged reference. As shown in \autoref{fig:eval-lc-single-backend}, equal-share MPS achieves hit rates of 5.9\%, 0.0\%, and 0.0\% on LC1--LC3, respectively, providing little or no deadline protection in these evaluated configurations. \sysname instead achieves 58.4\%, 62.6\%, and 66.5\%, corresponding to gains over MPS of 52.5, 62.6, and 66.5 percentage points. \sysname also exceeds the stronger temporal baseline by 12.6, 23.1, and 27.4 percentage points, respectively. This contrast indicates that fixed equal per-process caps alone are insufficient to maintain request-level deadline feasibility in the evaluated all-TensorRT workloads.

\myparagraphul{Mixed-Backend Workloads.}
We next replace the TensorRT DeepLab application in LC1--LC3 with PyTorch Compile at 15, 10, and 10~Hz, respectively, while the remaining applications continue to use TensorRT. All policies are evaluated in three 15-second runs. MPS uses the same tenant-count-based equal caps. As shown in \autoref{fig:eval-lc-compile-backend}, equal-share MPS achieves hit rates of 49.0\%, 7.8\%, and 7.3\%, whereas \sysname achieves 95.4\%, 89.1\%, and 87.8\%. The corresponding gains over MPS are 46.4, 81.3, and 80.5 percentage points. \sysname also exceeds the better-performing full-concurrency temporal baseline by 25.8, 19.0, and 19.0 percentage points, respectively. Under these mixed-backend configurations, the MPS gap is consistent with the inability of a fixed equal cap to adjust spatial capacity as request-level feasibility changes.

\myparagraphul{Cross-Backend LC1 Variants.}
Finally, we evaluate three LC1 variants in which YOLO26-L continues to use TensorRT at 60~Hz, while DeepLab uses TensorRT at 45~Hz, PyTorch Eager at 10~Hz, or PyTorch Compile at 15~Hz. Each policy is evaluated in three 15-second runs. MPS applies a 50\% cap to each of the two processes. As shown in \autoref{fig:eval-lc-mixed-backend}, equal-share MPS achieves hit rates of 5.9\%, 34.2\%, and 49.0\% in the TensorRT, PyTorch Eager, and PyTorch Compile variants, respectively. \sysname achieves 57.3\%, 92.9\%, and 95.6\%, corresponding to gains over MPS of 51.5, 58.7, and 46.7 percentage points. It also exceeds the stronger temporal baseline by 10.6, 31.9, and 26.1 percentage points, respectively. Because the DeepLab backend and offered rate vary together, neither the variation in MPS performance nor the corresponding gap to \sysname can be attributed to the backend alone.

\myparagraphul{\textbf{RQ1 Takeaways.}}
Across the three workload families, the baselines expose complementary limitations. Equal-share MPS constrains each process spatially but does not coordinate command release or dynamically reallocate capacity as per-inference feasibility changes. In contrast, kEDF and kSlack determine which queues may advance but do not control how GPU capacity is divided among concurrently runnable queues. \sysname addresses both limitations by combining recovered per-inference progress with model- and backend-specific capacity--latency profiles to derive minimum feasible TPC allocations, and by jointly enforcing command release and spatial allocation. Under the evaluated contention settings, \sysname outperforms both equal-share MPS and the temporal baselines in every displayed configuration. These results indicate that neither fixed equal-share spatial control nor temporal ordering alone matches the deadline compliance achieved by coordinating temporal admission with capacity allocation.

\subsection{SLO Protection under LC--BE Colocation (RQ2)}

\begin{figure}[!t]
    \centering
    \includegraphics[width=\linewidth]{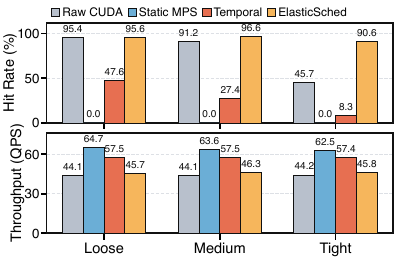}
    \caption{\textbf{LC--BE Colocation Tradeoff.} Pooled LC deadline hit rate and BE throughput under raw CUDA, MPS, temporal-only control, and \sysname. Temporal-only control reports the best-performing evaluated temporal configuration.}
    \label{fig:eval-mix-joint}
\end{figure}

RQ2 asks whether coordinating command release with GPU-capacity allocation can preserve LC deadline compliance while allowing BE work to progress. \autoref{fig:eval-mix-joint} evaluates this tradeoff on Mix1--Mix3 under loose, medium, and tight deadlines.

\begin{figure*}[!t]
    \centering
    \begin{minipage}[b][][b]{0.245\textwidth}
        \centering
        \includegraphics[width=\linewidth]{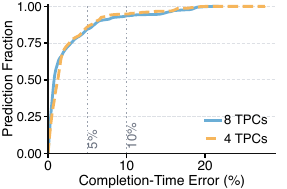}
        \captionof{figure}{\textbf{Estimation Error CDF.} Pooled completion-time APE at 4 and 8 TPCs.}
        \label{fig:eval-progress-overall}
    \end{minipage}
    \hfill
    \begin{minipage}[b][][b]{0.49\textwidth}
        \centering
        \includegraphics[width=\linewidth]{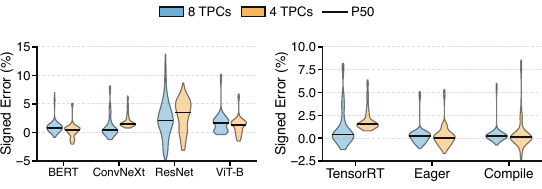}
        \captionof{figure}{\textbf{Signed Error Distributions.} TensorRT models (left) and ConvNeXt backends (right); P1--P99 violins with horizontal P50 lines.}
        \label{fig:eval-progress-signed}
    \end{minipage}
    \hfill
    \begin{minipage}[b][][b]{0.245\textwidth}
        \centering
        \includegraphics[width=\linewidth]{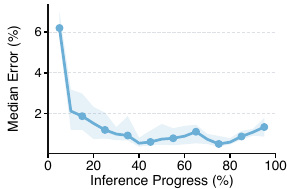}
        \captionof{figure}{\textbf{Error over Progress.} Median completion-time APE with 95\% bootstrap confidence intervals.}
        \label{fig:eval-progress-curve}
    \end{minipage}
\end{figure*}

We compare raw CUDA, static MPS, temporal-only control, and full \sysname. Temporal-only control determines which applications may advance, whereas full \sysname also allocates GPU capacity among concurrent applications. All Mix1--Mix3 applications use TensorRT. For each LC application with nominal request interval $T$, the loose, medium, and tight tiers set its deadline to $0.9T$, $0.7T$, and $0.5T$, respectively. Each workload--tier--policy configuration is evaluated in three independent 30-second runs, yielding 108 runs in total. For each tier and policy, we pool LC request outcomes and BE completions across workloads and repetitions to compute the reported LC deadline hit rate and BE throughput.

\autoref{fig:eval-mix-joint} presents the resulting protection--throughput tradeoff. Full \sysname achieves pooled LC deadline hit rates of 95.6\%, 96.6\%, and 90.6\% under the loose, medium, and tight tiers, respectively. Raw CUDA achieves 95.4\%, 91.2\%, and 45.7\% under the loose, medium, and tight tiers, respectively. \sysname exceeds these values by 0.2, 5.4, and 44.9 percentage points. Temporal-only control reaches 47.6\%, 27.4\%, and 8.3\%, whereas static MPS yields no LC deadline hits in the evaluated configurations. This protection comes at the cost of lower BE throughput than under MPS and temporal-only control. \sysname sustains 45.7--46.3 queries/s, which is 3.5\%--5.0\% higher than raw CUDA but below the 57.4--57.5 queries/s of temporal-only control and the 62.5--64.7 queries/s of MPS.

\myparagraphul{\textbf{RQ2 Takeaways.}}
\sysname maintains pooled LC deadline hit rates of 90.6--96.6\% across the three deadline tiers while sustaining 45.7--46.3 queries/s for colocated BE work, 3.5\%--5.0\% above raw CUDA. Although MPS and temporal-only control deliver higher BE throughput, their LC hit rates are substantially lower, especially under tight deadlines. Thus, by jointly controlling command release and GPU allocation, \sysname uses GPU capacity effectively to protect LC workloads across processes while preserving useful progress for colocated BE work.

\subsection{Runtime Mechanism Characterization (RQ3)}

RQ3 characterizes the accuracy, responsiveness, and runtime cost of \sysname's online scheduling mechanisms. We evaluate completion-time prediction accuracy, the responsiveness of the progressive-launch window, and inference-latency and CPU overhead.

\myparagraphul{Progress Estimator Accuracy.}
At each progress checkpoint, we predict completion time as the active elapsed time plus the estimated remaining time and report both absolute percentage error (APE) and signed percentage error. The evaluation covers six TensorRT models, as well as ConvNeXt under three inference backends, at both 4 and 8 TPCs. After de-duplicating the shared TensorRT--ConvNeXt cases, the matrix contains 16 conditions, each repeated in three fresh processes. Each run uses 20 online-only calibration inferences followed by 200 evaluation inferences, yielding 9,600 evaluation inferences without offline profile seeding.

For the 169,583 checkpoint-level predictions collected during benchmarking, the median completion-time APE is 1.01\%. Overall, 85.3\% and 94.2\% of predictions fall within 5\% and 10\% error, respectively, and the 95th-percentile error is 11.66\%. These results indicate that the estimator provides completion-time estimates that are sufficiently accurate for online feasibility decisions. Nevertheless, errors in the tail warrant caution when individual estimates are interpreted as exact completion times.

\begin{figure*}[!t]
    \centering
    \begin{minipage}[b][][b]{0.32\textwidth}
        \centering
        \includegraphics[width=\linewidth]{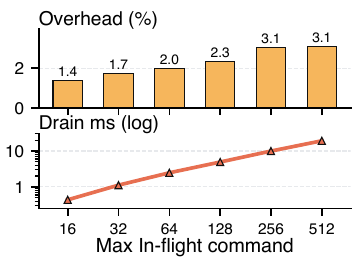}
        \captionof{figure}{\textbf{In-Flight Window.} ViT-L/16 latency overhead and queue-drain time as the launch window grows.}
        \label{fig:eval-overhead-queue}
    \end{minipage}
    \hfill
    \begin{minipage}[b][][b]{0.32\textwidth}
        \centering
        \includegraphics[width=\linewidth]{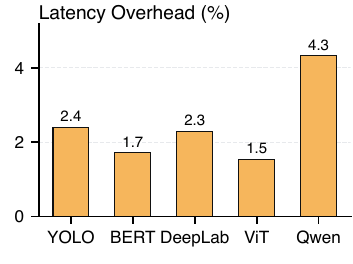}
        \captionof{figure}{\textbf{Runtime Overhead.} Per-model latency overhead of \sysname's interception and queueing path.}
        \label{fig:eval-overhead-model}
    \end{minipage}
    \hfill
    \begin{minipage}[b][][b]{0.32\textwidth}
        \centering
        \includegraphics[width=\linewidth]{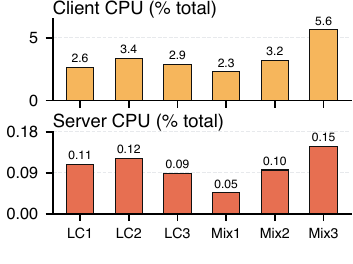}
        \captionof{figure}{\textbf{CPU Overhead.} Client and Scheduler Service CPU use across LC and colocation runs.}
        \label{fig:eval-overhead-cpu}
    \end{minipage}
\end{figure*}

\begin{figure*}[!t]
    \centering
    \begin{minipage}[b][][b]{0.36\textwidth}
        \centering
        \includegraphics[width=\linewidth]{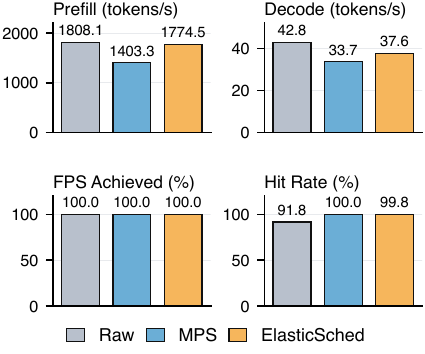}
        \captionof{figure}{\textbf{DNN--LLM Colocation.} Foreground ViT deadline hit rate and background LLM prefill and decode throughput under Raw CUDA, MPS, and \sysname.}
        \label{fig:eval-llm-policy}
    \end{minipage}
    \hfill
    \begin{minipage}[b][][b]{0.62\textwidth}
        \centering
        \includegraphics[width=\linewidth,height=0.50\linewidth]{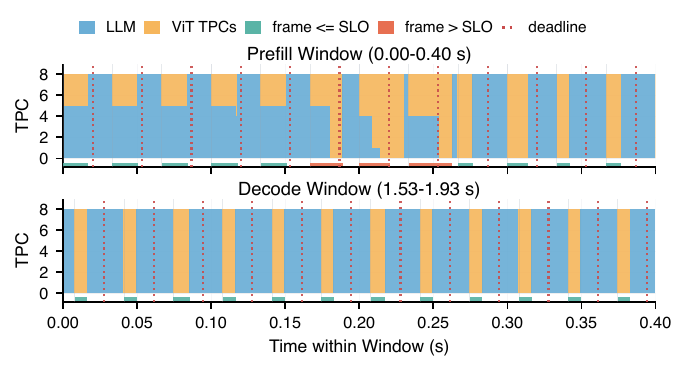}
        \captionof{figure}{\textbf{Dynamic Capacity Shifting.} TPC allocations during selected prefill and decode intervals are shown, with frame markers indicating ViT deadline outcomes.}
        \label{fig:eval-llm-windows}
    \end{minipage}
\end{figure*}

\myparagraphul{Launch-Window Responsiveness.}
The progressive command-launching mechanism must maintain enough in-flight work for asynchronous execution while bounding the delay that already-issued commands introduce between a new control action and its effect. For ViT-L/16, \autoref{fig:eval-overhead-queue} shows that increasing the maximum in-flight window from 16 to 512 commands increases queue-drain time from 0.44 to 19.19~ms, while normalized inference latency changes from 1.014$\times$ to 1.031$\times$. A larger window therefore weakens control responsiveness without improving steady-state latency in this sweep. We consequently select a synchronization batch of 8 commands and a maximum of 16 in-flight commands (8/16) for the full-capacity window. For ViT-L/16, this setting reduces the measured queue-drain time to 0.44~ms compared with larger windows while adding 1.4\% inference-latency overhead.

\myparagraphul{Runtime Overheads.}
Across the evaluated models, \autoref{fig:eval-overhead-model} reports normalized inference latencies of 1.015$\times$--1.043$\times$ for the interception and queueing path, corresponding to 1.5\%--4.3\% overhead. Across the six LC and colocation workloads, \autoref{fig:eval-overhead-cpu} shows that process-local clients use 2.30\%--5.65\% of total CPU capacity, whereas the Scheduler Service uses 0.05\%--0.15\%. The Scheduler Service therefore incurs only a small host-side cost. Most measured CPU use is attributable to the process-local interception and queue-management paths. Together, the latency and CPU measurements show that the online mechanisms add modest runtime cost across the evaluated workloads.

\myparagraphul{\textbf{RQ3 Takeaways.}}
We conclude that The progress estimator achieves a median APE of 1.01\%, with 94.2\% of checkpoint predictions falling within 10\% error. These results indicate that its completion-time estimates are sufficiently accurate for online feasibility decisions. The selected full-capacity 8/16 launch window limits the measured queue-drain delay to 0.44~ms on ViT-L/16, providing sufficiently fine-grained responsiveness for temporal suspension and spatial reallocation. Across the evaluated models and workloads, inference-latency overhead remains at most 4.3\%, client CPU use at most 5.65\%, and Scheduler Service CPU use at most 0.15\%, showing that these estimation and enforcement mechanisms operate with modest runtime cost on the evaluated platform.

\subsection{Applicability to LLM Serving (RQ4)}
RQ4 asks whether \sysname can protect the frame-level deadlines of a foreground DNN while preserving the throughput of a colocated autoregressive LLM with distinct prefill and decode phases. \autoref{fig:eval-llm-policy} reports the end-to-end protection--throughput tradeoff, while \autoref{fig:eval-llm-windows} shows how \sysname reallocates GPU capacity around foreground frames. We run ViT-L/16 at 30 FPS with a 20~ms per-frame deadline while a background LLM processes a prompt through separate prefill and decode phases. We compare raw CUDA concurrency, static MPS, and \sysname over a 60~s evaluation window.

\autoref{fig:eval-llm-policy} presents the end-to-end tradeoff. Raw sharing provides the highest LLM throughput but meets the ViT deadline for only 91.8\% of frames. Static MPS raises the foreground deadline hit rate to 100.0\%, but reduces prefill and decode throughput to 1403.3 and 33.7 tokens/s. \sysname misses 3 of 1,800 frames, yielding a 99.8\% deadline hit rate, while improving prefill and decode throughput over MPS by 26.4\% and 11.5\%, respectively. Relative to raw sharing, \sysname retains 98.1\% of prefill throughput and 87.8\% of decode throughput. Under raw sharing, the mean and p99 ViT latencies are 15.10 and 20.42~ms, respectively. \sysname reduces them to 9.27 and 13.43~ms. Its maximum latency reaches 29.61~ms, consistent with the three remaining deadline misses.

\autoref{fig:eval-llm-windows} shows how \sysname realizes this tradeoff over time. Across the 56.0~s reconstructed serving window, the duration-weighted allocation averages 5.8 TPCs for the LLM and 2.2 TPCs for ViT. During the selected prefill and decode intervals, \sysname temporarily shifts TPCs from the LLM to ViT around foreground frames rather than maintaining a fixed foreground reservation.

\myparagraphul{\textbf{RQ4 Takeaways.}}
\sysname achieves a 99.8\% foreground deadline hit rate while retaining 98.1\% of raw prefill throughput and 87.8\% of raw decode throughput. Compared with static MPS, it improves prefill and decode throughput by 26.4\% and 11.5\%. The allocation trace shows that \sysname dynamically shifts capacity around foreground frames rather than maintaining a fixed reservation. Together, these results show that \sysname's cross-process coordination of command release and GPU allocation remains effective in the evaluated DNN--LLM colocation setting, protecting foreground deadlines while preserving background LLM progress.

\section{Conclusion}
\label{sec:conclusion}

Edge GPU platforms colocate DNN inference applications across independent processes, but conventional sharing mechanisms cannot translate per-inference service-level objectives (SLOs) into coordinated command-release and capacity decisions. \sysname closes this gap by recovering inference state from per-stream controlled queues, estimating remaining time under candidate capacities, and jointly scheduling command release and stream-scoped GPU capacity. Across the three all-TensorRT latency-critical workloads, \sysname improves deadline compliance over deadline-aware temporal scheduling, with larger gains in the more demanding colocations. In mixed latency-critical and throughput-oriented workloads, it maintains deadline compliance as timing constraints tighten, whereas deadline compliance under uncoordinated CUDA sharing degrades sharply. These results show that coordinating command release with capacity allocation improves SLO enforcement across both workload classes on the evaluated edge GPU.

\IEEEtriggeratref{27}

\end{document}